# Large-Area Interlayer Domain Formation in 3R-$MoS_2$ by Gold-Assisted Exfoliation: Towards Scalable Moiré Engineering

Mariana M. Gomes[1,2*], Aitor Zambudio[1,2,3], Andres Castellanos-Gomez[5], Carmen Munuera[5], Álvaro Rodríguez[1,2,5*], Pablo Ares[1,2,4]

[1]Departamento de Física de la Materia Condensada, Universidad Autónoma de Madrid

[2]Condensed Matter Physics Center (IFIMAC), Universidad Autónoma De Madrid, Madrid 28049, Spain.

[3]Optics and Nanophysics Research Center, Universidad de Murcia, Murcia, Spain

[4]Instituto Nicolás Cabrera (INC), Universidad Autónoma de Madrid, Madrid 28049, Spain.

[5]Instituto de Ciencia de Materiales de Madrid (ICMM-CSIC), C. Sor Juana Inés de la Cruz, 3, Madrid, 28049, Spain.

*Corresponding author(s): alvaro.rodriguezr@uam.es, mariana.mgomes@uam.es

## Abstract

Generating large-area interlayer domain landscapes in van der Waals materials remains challenging without deterministic layer assembly or rotational alignment. Here, we show that gold-assisted exfoliation spontaneously produces extended domain landscapes in bilayer and trilayer 3R-$MoS_2$, spanning tens of micrometers without intentional twisting or additional strain engineering. Kelvin probe force microscopy reveals triangular, elongated, and irregular domains with discrete surface-potential levels, while spatially correlated Raman spectroscopy provides complementary vibrational contrast. Domain formation correlates with the strength of $MoS_2$-Au coupling, and the surface-potential contrast disappears upon Au removal without recovery after redeposition. These findings suggest that the mechanical conditions established during exfoliation promote interlayer reorganization, potentially involving the coexistence of moiré reconstruction and shear-induced sliding. By simultaneously enabling large-area crystal isolation and interlayer reorganization, gold-assisted exfoliation offers a potential route toward scalable interlayer domain engineering and, ultimately, the generation of extended moiré structures without deterministic layer assembly.

# Introduction

The emergence of moiré superlattices has transformed the field of two-dimensional (2D) materials by demonstrating how small variations in lattice registry can generate electronic, optical, and structural properties absent in the constituent layers.[1–4] Long-wavelength moiré potentials arise when adjacent lattices are slightly mismatched through rotational misalignment or differences in their lattice periodicities. The resulting interfacial landscapes provide opportunities to tailor electronic and optical responses, as well as stacking-dependent polarization.[1,5–7]

Realizing these opportunities over extended areas requires fabrication strategies that combine control of the relative layer alignment with uniform interfacial contact. Deterministic transfer and stacking offer powerful routes to moiré engineering, but maintaining a uniform twist angle and clean interfaces across large overlapping regions remains experimentally demanding.[8] These limitations motivate alternative strategies that generate large-area interlayer domain landscapes directly during crystal preparation, without requiring deterministic layer assembly.

Twist, however, is not the only route to generate a moiré pattern. A mismatch between the lattice periodicities of adjacent layers can produce an analogous long-wavelength modulation.[9] While such mismatch occurs intrinsically in heterostructures composed of materials with different lattice constants, it can also be introduced between otherwise identical layers through heterostrain, when adjacent layers experience different lattice deformations.[10] Heterostrain therefore provides an additional degree of freedom for generating and reshaping moiré patterns, modifying their periodicity, symmetry, and orientation without relying exclusively on rotational alignment.[11–13] Recent experiments have exploited this principle using controlled mechanical perturbations, including thin-film stressors, to impose heterostrain and engineer extended moiré landscapes.[14–16]

When the energy gained by adopting favorable stacking configurations becomes comparable to the elastic cost of deforming the layers, interlayer relaxation can substantially reconstruct the moiré landscape.[17,18] This reconstruction can produce extended domains of energetically favorable stacking configurations, often displaying triangular geometries reflecting the underlying crystal symmetry, while the accumulated mismatch becomes concentrated within narrow domain walls.[19,20] The resulting morphology is governed by a balance between interlayer adhesion, intralayer elasticity, lattice mismatch, and local strain.[2,21–23]

Rhombohedral 3R-$MoS_2$ provides a particularly sensitive platform for investigating interlayer reconstruction. Unlike centrosymmetric 2H stacking, 3R-$MoS_2$ lacks inversion symmetry and supports stacking-dependent out-of-plane polarization.[24–27] Different polarization states are associated with distinct interlayer registries that can be connected through small lateral displacements between neighboring layers.[28–32] Such sliding enables the formation, growth, and rearrangement of domains separated by domain walls.[33–35] This structural degree of freedom underlies sliding ferroelectricity in rhombohedral $MoS_2$ and makes its domain landscape particularly sensitive to mechanical perturbations.[36–38] Such mechanically induced stacking-domain formation does not necessarily require an underlying moiré lattice mismatch.

Mechanical exfoliation itself can provide such a perturbation. Shear strain generated during exfoliation of 3R-$MoS_2$ has been shown to trigger collective interlayer slip events, producing domains with different stacking configurations, [39] while more recent studies have correlated strain with domain formation in 3R-$MoS_2$ bilayers.[37] Polarization switching through the release of pinned domain walls has also been demonstrated.[40,41] Together, these observations establish that mechanical stress can reorganize interlayer stacking through relative sliding and domain-wall motion, with local pinning influencing the extent and spatial distribution of the resulting domains.

This framework becomes particularly relevant in the context of gold-assisted exfoliation, which exploits the strong interaction between chalcogen atoms and Au to isolate large-area atomically thin crystals, with lateral dimensions approaching those of the parent bulk crystal.[42–46] Crucially, the Au/TMDC interface is not mechanically passive, as Au induces substantial biaxial strain in the layer directly bound to the substrate, strongly weakening its coupling to the adjacent layer.[47] In a bilayer or trilayer that remains on the substrate, this asymmetric interaction may anchor the bottommost layer while allowing the upper layers greater freedom to undergo relative displacement during exfoliation. Under these conditions, mechanical shear could promote interlayer sliding, while differential strain or small local rotations between adjacent layers could introduce the relative lattice mismatch required for moiré reconstruction. Both processes could occur simultaneously during exfoliation, with their relative contributions varying according to the local mechanical conditions. Whether this interplay can generate extended domain landscapes directly during gold-assisted exfoliation remains unexplored.

Here, we show that bilayer and trilayer 3R-$MoS_2$ exfoliated directly onto polycrystalline Au spontaneously develop extended interlayer domain landscapes comprising triangular, elongated and irregular regions spanning tens of micrometers. Kelvin probe force microscopy reveals discrete surface-potential states that spatially correlate with changes in the Raman response. Importantly, our results establish an experimental correlation between the strength of the $MoS_2$-Au interaction and the emergence of extended domain landscapes. The KPFM contrast disappears after Au removal and is not recovered upon redeposition onto fresh Au, further supporting a central role for the initial substrate interaction. These findings suggest that gold-assisted exfoliation can simultaneously enable large-area crystal isolation and interlayer reorganization, providing a potential route to generating large-area domain landscapes without deterministic layer assembly.

# Results

## Emergence of large-scale interfacial patterns

We examined whether the strong $MoS_2$-Au interaction involved in gold-assisted exfoliation affects few-layer regions that remain on the Au surface after exfoliation. As illustrated in Figure 1a, bulk 3R-$MoS_2$ is brought into contact with a freshly deposited polycrystalline Au film and mechanically cleaved, exploiting the strong affinity between Au and the chalcogen-terminated $MoS_2$ surface, without any deterministic transfer, rotational alignment, or strain-engineering step.

Gold-assisted exfoliation produces exceptionally large $MoS_2$ layers, as illustrated by the optical image in Figure 1b. Monolayer regions routinely extend over hundreds of micrometers, while individual bilayer regions can exceed 100 µm in lateral dimensions without specific optimization. These lateral dimensions can substantially exceed those of the overlapping bilayer regions typically obtained by deterministic transfer, where the overlap is constrained by the dimensions of the individual constituent flakes. AFM topography confirms the structural continuity and layer thicknesses of these regions (Figures 1c and S1).

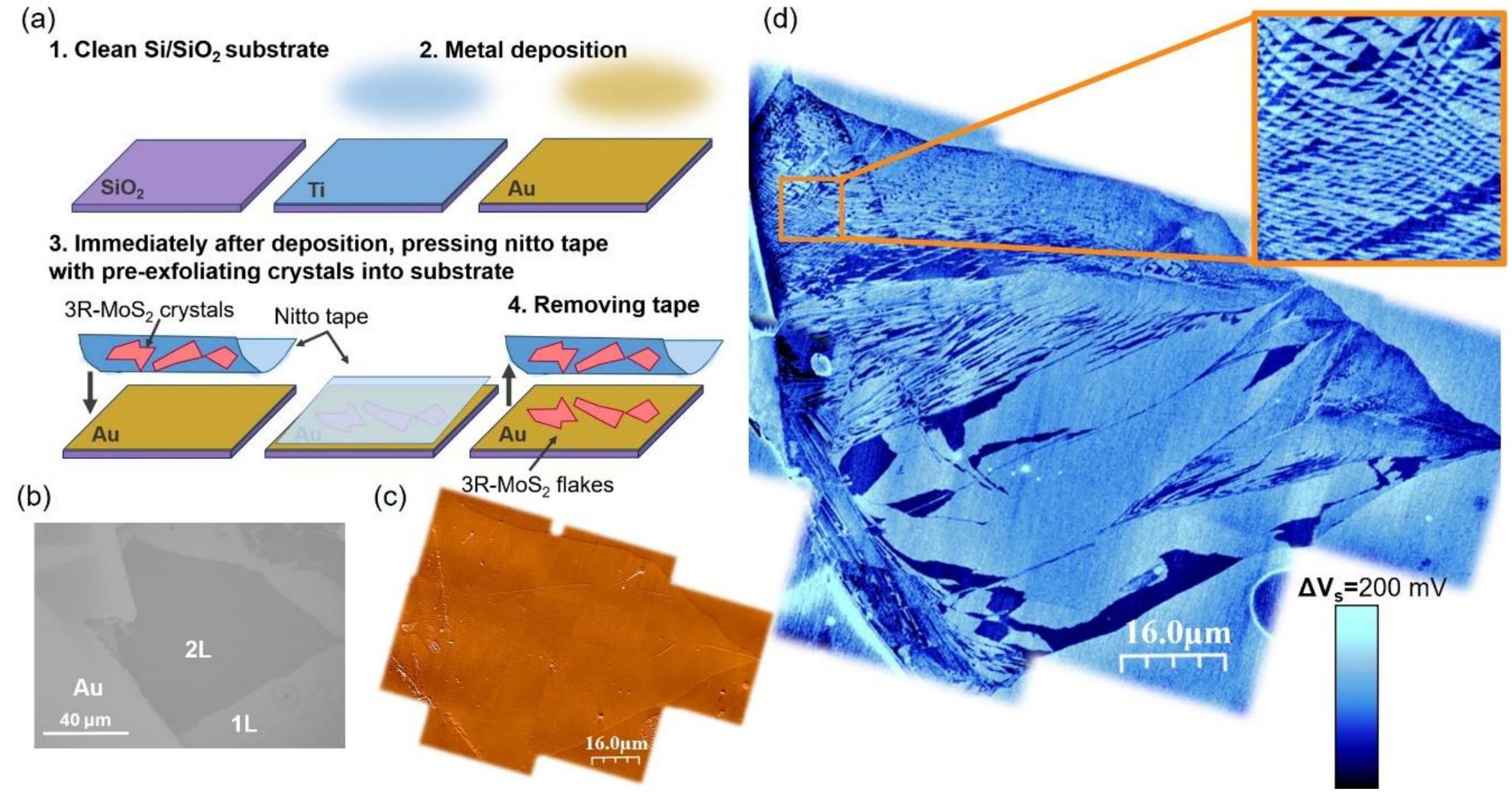

**Figure 1. Spontaneous emergence of large-scale moiré-like patterns during gold-assisted exfoliation.** (a) Schematic of the gold-assisted exfoliation process. (b) Optical microscopy image of the exfoliated flake on Au. (c) AFM edge-enhanced topography of the same flake, identifying the 2L region and showing the absence of corresponding KPFM features. (d) Large-area KPFM image of the same flake, revealing the surface-potential patterns.

Kelvin probe force microscopy (KPFM) reveals an extensive surface-potential landscape across the bilayer regions, despite their relatively featureless topography. The patterns comprise features ranging from submicrometer dimensions to several micrometers, distributed throughout the bilayer regions (Figure 1d). Similar patterns were reprodevaporaucibly observed in independently prepared samples (Figure S2). Thus, a single gold-assisted exfoliation step produces not only large-area few-layer 3R-$MoS_2$ crystals, but also extended mesoscale domain landscapes that are not apparent in topographic imaging.

## Domain morphologies and discrete surface-potential states

The domain landscapes generated during exfoliation exhibit distinct morphologies. The most regular configurations consist of sharply defined triangular domains extending over several micrometers (Figure 2a), whereas other regions develop predominantly elongated domains with nearly parallel boundaries (Figure 2b), or large irregular and interconnected networks (Figure 2c). Additional examples from independently prepared samples are shown in Figure S2. Despite these morphological differences, all three configurations exhibit well-defined boundaries separating regions with discrete surface-potential levels rather than a continuously varying potential.

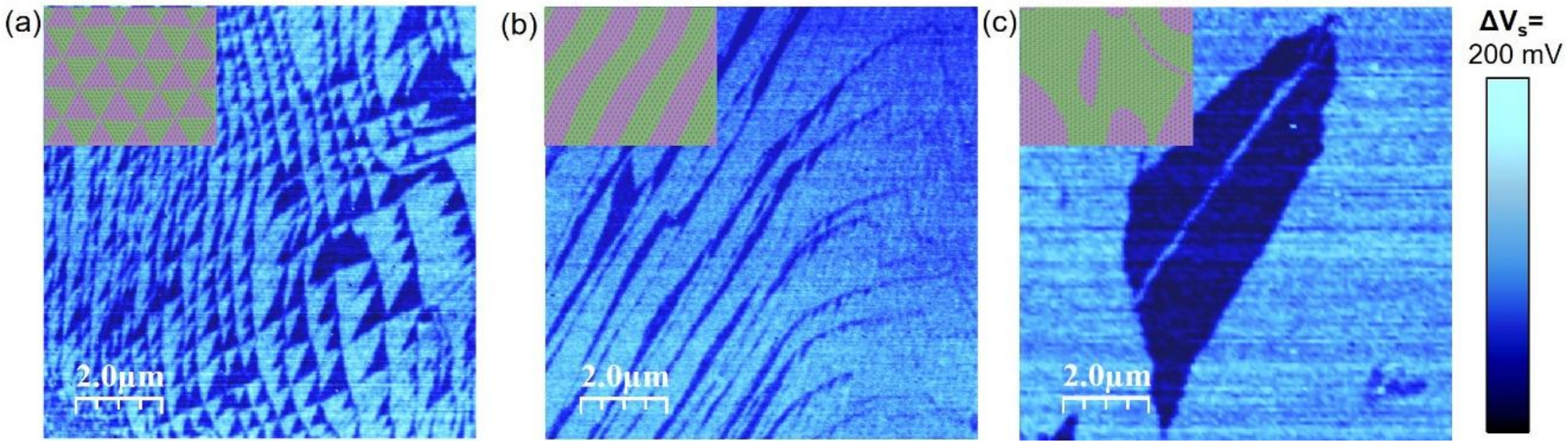

**Figure 2. Imaging diverse landscape of domain morphologies with KPFM**. (a) Triangular domains. (b) Elongated line-like domains. (c) Irregular interconnected domains. Insets in each panel schematically illustrate the proposed atomic reorganization underlying each morphology.

The potential distribution extracted from the triangular region in Figure 2a resolves distinct populations rather than a single broadened distribution, demonstrating that neighboring domains occupy discrete surface-potential states (Figure S3). Line profiles and measurements acquired under different KPFM conditions confirm the reproducibility of these potential differences (Figure S5), supporting the reproducibility of the observed contrast.

The number of resolved potential states depends on layer number. Bilayer regions display two discrete potential levels, whereas trilayer regions exhibit additional states (Figures S4 and S6). Bias-dependent KPFM measurements show that the potential differences between neighboring domains persist under different applied biases, supporting the robustness of the observed electrostatic contrast (Figures S5 and S6). Together, the discrete surface-potential states and their dependence on layer number are consistent with an interlayer origin of the observed domain landscapes, although the present measurements do not establish the atomic stacking configurations of individual domains.

The diversity of domain morphologies suggests that gold-assisted exfoliation may promote different regimes of interlayer reorganization, potentially involving both mechanically induced sliding and moiré reconstruction. Spatial variations in mechanical stress, differential strain, and local pinning could influence their relative contributions, giving rise to the distinct patterns observed.

## Raman signatures and dependence on $MoS_2$-Au coupling

To probe the domain landscape independently of its surface-potential contrast, we performed spatially correlated KPFM and Raman measurements on the same bilayer regions. The spatial map of the out-of-plane $A_1(H)$ mode position reproduces the same triangular organization resolved by KPFM (Figures 3a and b), with neighboring domains exhibiting distinct Raman shifts (Figure 3c). In contrast, the $A_1(L)$ and E-mode components do not show a comparable spatial correlation with the KPFM domains (Figure S7). The spatial modulation of the $A_1(H)$ thus provides a vibrational fingerprint of the domain landscape, demonstrating that the same mesoscale organization can be resolved by both electrostatic and optical measurements. The selective correlation of the KPFM domains with the $A_1(H)$ component, rather than the $A_1(L)$ component more strongly associated with substrate-induced electronic effects, suggests that local doping variations alone cannot fully account for the observed domain contrast.

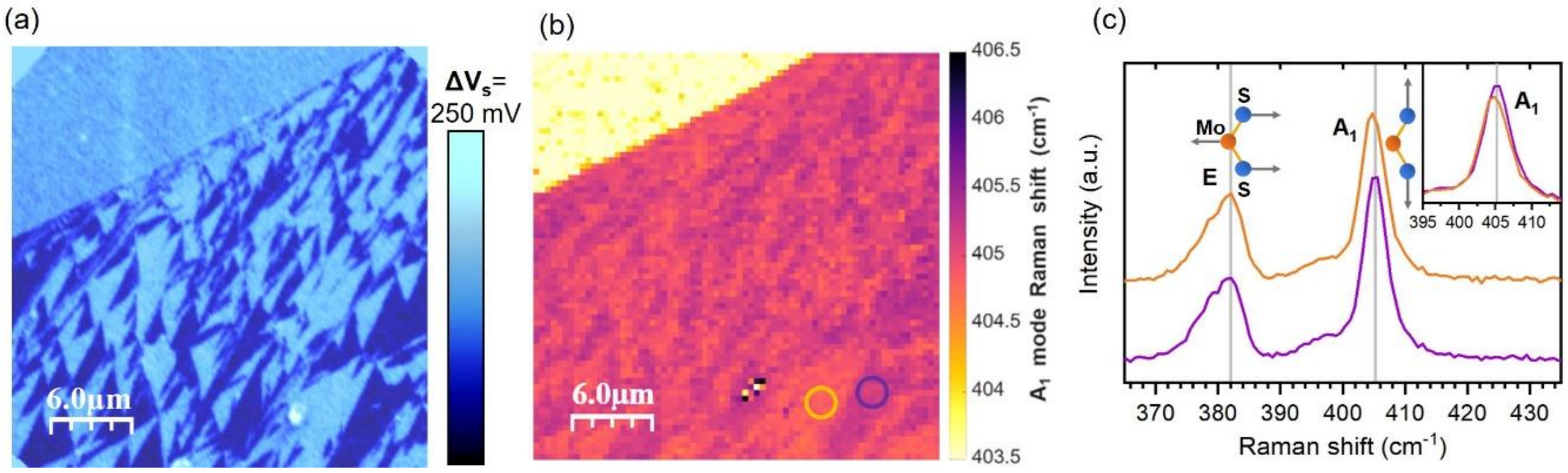

**Figure 3**. **Correlation between surface-potential domains and Raman response**. (a) KPFM image of a representative bilayer 3R-$MoS_2$ region showing triangular domains. (b) Spatial map of the $A_1$ Raman-mode position acquired over the same region, reproducing the triangular domain pattern. (c) Average Raman spectra acquired from two neighboring domains identified in (a,b). The acquisition areas are marked in the intensity map using matching colors. Inset: Enlarged view of the $A_1$ mode, highlighting the frequency shift between the two domains.

Raman spectroscopy also provides insight into the role of the Au substrate in pattern formation. The occurrence of patterns varies between independently exfoliated samples, with pronounced domain structures in some and strongly reduced or absent patterning in others. To determine whether this variability reflects differences in the $MoS_2$-Au interaction, Raman spectra were acquired from monolayer regions of samples grouped according to the presence or absence of KPFM patterns in their bilayer regions (Figures 4a-e), as monolayer spectra provide a sensitive spectroscopic probe of the $MoS_2$-Au interaction without contributions from interlayer coupling.[43]

Previous studies have shown that the strong interaction between monolayer $MoS_2$ and Au induces heterogeneous strain and charge doping, resulting in a characteristic splitting of the out-of-plane Raman mode.[43] This mode is denoted $A_1$ rather than $A_1$’ because the interaction with the Au substrate lowers the symmetry of monolayer $MoS_2$, modifying the Raman selection rules and activating otherwise symmetry-forbidden modes, as previously demonstrated.[48] The splitting gives rise to lower-frequency $A_1(L)$ and higher-frequency $A_1(H)$ components. The former is predominantly associated with regions strongly interacting with Au and experiencing electron doping, whereas the latter is attributed to regions with weaker substrate coupling.[43] Accordingly, their relative intensities provide a spectroscopic indicator of the extent of $MoS_2$-Au interaction.

Clear differences are observed between the two groups. Samples exhibiting pronounced domain patterns show a considerably more intense $A_1(L)$ component and an additional symmetry forbidden E-type mode near 280 $cm^{-1}$, both previously associated with strong $MoS_2$-Au interaction.[48] By contrast, pattern-free samples show a Raman response resembling that of weakly interacting or freestanding $MoS_2$. This distinction is quantified through the intensity ratio $I(A_1(H))/I(A_1(L))$, which is systematically lower in patterned samples (Figure 4f), reflecting a relatively stronger $A_1(L)$ component and consistent with stronger $MoS_2$-Au interfacial coupling. In contrast, Raman spectra acquired from adjacent bilayer regions do not exhibit similarly distinct differences between patterned and pattern-free samples (Figure S8), highlighting the monolayer response as a more sensitive spectroscopic indicator of the $MoS_2$-Au interaction. In addition, the in-plane E mode exhibits variations in peak position and relative spectral intensity, both within patterned samples and between patterned and pattern-free samples (Figure 4). Given the sensitivity of this mode to lattice deformation, these differences may reflect variations in the strain state of $MoS_2$, potentially associated with the stronger substrate interaction observed in patterned samples. Together, these observations establish a correlation between the spectroscopic signatures of strong $MoS_2$-Au interaction and the emergence of extended domain landscapes in few-layer 3R-$MoS_2$.

To assess whether surface roughness could contribute to the observed variability in pattern formation, we compared the AFM topography of monolayer regions from patterned and pattern-free samples (Figure S9). Both groups exhibit similarly low surface roughness, indicating that differences in surface topography alone are unlikely to account for the presence or absence of patterns. Friction-force measurements reveal distinct mechanical responses between neighboring domains (Figure S10), providing additional evidence that the KPFM contrast is associated with physically distinct interfacial regions.

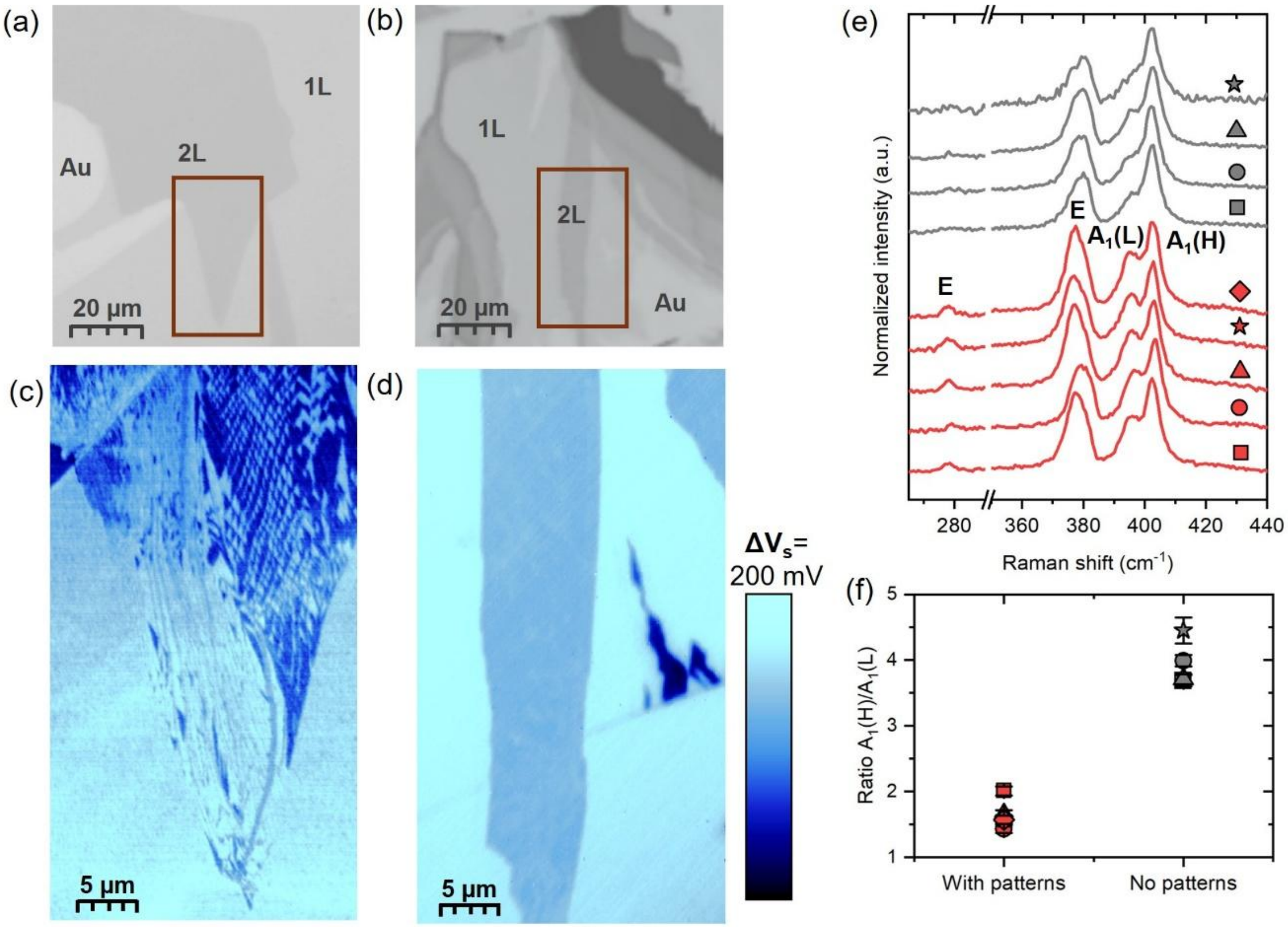

**Figure 4. Correlation between domain formation and $MoS_2$-Au coupling.** (a,b) Optical images of two representative samples corresponding with strong and weak $MoS_2$-Au coupling, respectively. (c,d) KPFM images of the bilayer regions marked in (a) and (b), showing pronounced surface-potential patterns in the strongly coupled sample (c) and no detectable pattern in the weakly coupled sample (d). (e) Raman spectra acquired from monolayer regions of different exfoliated samples. Gray spectra correspond to samples in which bilayer regions do not exhibit KPFM patterns, whereas red spectra correspond to samples in which bilayer regions show pronounced patterns. (f) Intensity ratio between the high-frequency and low-frequency $A_1$ components, $I(A_1(H))/I(A_1(L))$, for samples with and without patterns.

## Role of the initial Au interface in pattern formation

A key question is whether the observed surface-potential landscape depends on the specific conditions established during gold-assisted exfoliation or can be reproduced by subsequently bringing few-layer $MoS_2$ into contact with Au. To address this, we followed the same flakes through removal and subsequent reintroduction of the Au interface.

Figure 5a shows the original Au-supported state, in which the characteristic domain landscape is clearly resolved by KPFM. The underlying Au film was then selectively removed using a PVA-assisted etching procedure developed in this work (see Supplementary Information). This method preserves the $MoS_2$ flakes on the underlying Ti layer, even in monolayer regions, and allows recovery of their photoluminescence (PL) response after Au removal (Figure S11). Following Au removal, the KPFM domain contrast disappears, while Raman measurements show a recovery toward the response of weakly substrate-coupled $MoS_2$ (Figure 5b), consistent with the elimination of the strong initial $MoS_2$-Au interaction. Subsequent redeposition onto fresh Au neither restores the original KPFM contrast nor recovers the initial Raman response (Figures 5c and 5d). Similar behavior is observed in bilayer and trilayer regions, where the two and three distinct surface-potential levels initially resolved on Au are no longer distinguishable after its removal (Figures S12 and S13).

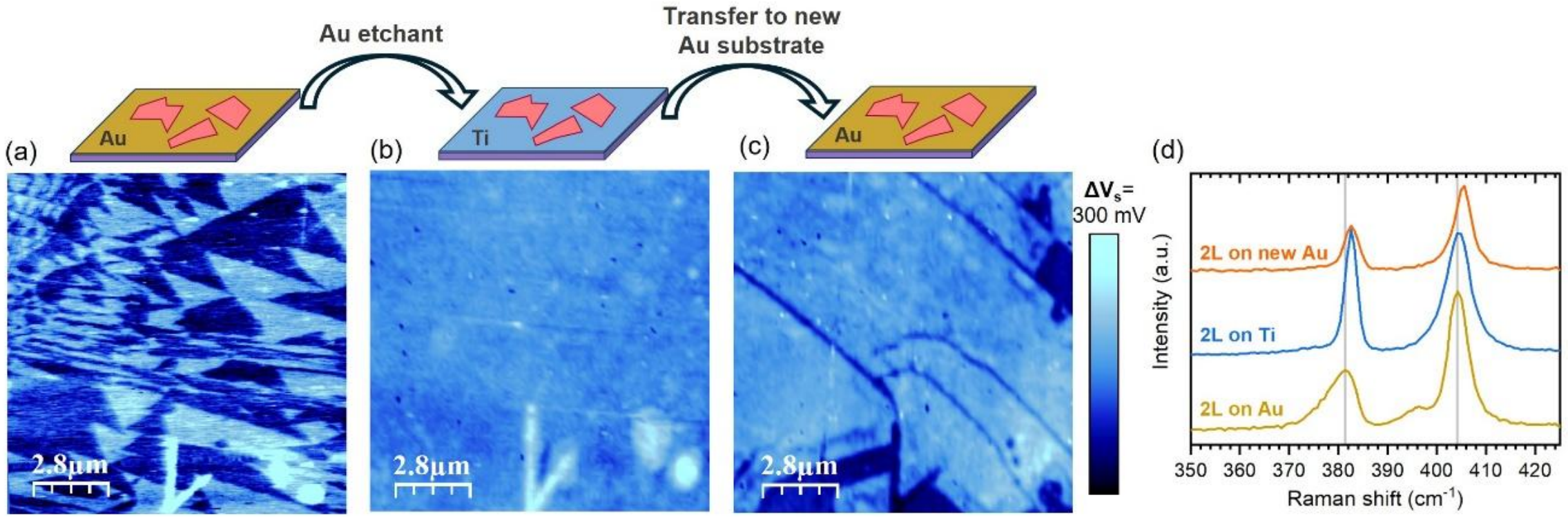

**Figure 5. Loss of domain contrast upon Au removal and absence of recovery after redeposition.** KPFM image of the original Au-supported flake, showing the surface-potential domain landscape. (b) KPFM image after Au removal, showing the disappearance of the domain contrast. (c) After redeposition onto fresh Au, showing that the original contrast is not recovered. (d) Raman spectra corresponding to the three states shown in (a–c).

Please note that in Figure 5d both Raman peaks are shifted towards higher wavenumbers after removing the initial Au substrate and transfer onto fresh new Au. Importantly, this is indicative of a biaxial strain release,[49] emphasizing the role of strain induced by the Au-assisted exfoliation in the appearance of interfacial patterns.

# Discussion

Our results point to a mechanically driven interlayer reorganization as the origin of domain landscape generated during gold-assisted exfoliation. The strong interaction with Au creates an asymmetric mechanical environment in which the bottommost $MoS_2$ layer is strongly coupled to the substrate, while the upper layers may undergo relative displacement during exfoliation. These conditions could promote interlayer sliding and introduce local differences in strain or rotational alignment between adjacent layers, potentially enabling moiré reconstruction. Both processes may contribute to the resulting domain landscapes, with their relative importance depending on the local mechanical conditions. The correlation between domain formation and $MoS_2$-Au coupling strength, together with the absence of contrast recovery after Au removal and redeposition, supports a central role for the initial substrate interaction.

This picture is consistent with previous studies showing that the $MoS_2$-Au interaction induces biaxial strain in the Au-bound layer and that exfoliation-induced shear can trigger collective interlayer slip in rhombohedral $MoS_2$.[39,47] Our results extend these findings by establishing an experimental correlation between the strength of $MoS_2$-Au coupling, assessed through the monolayer Raman response, and the emergence of extended domain landscapes in adjacent few-layer regions. In addition to the characteristic changes in the $A_1$ mode, variations in the position and spectral profile of the in-plane E mode suggest differences in the local strain state, potentially associated with the substrate interaction.

The coexistence of triangular, elongated, and irregular domains suggests that interlayer reorganization does not proceed uniformly across the exfoliated crystal. The well-defined triangular domains may arise from moiré reconstruction driven by small differences in strain or rotational alignment between adjacent layers, with their geometry reflecting the underlying crystallographic symmetry and stacking-energy landscape. Similar triangular networks of reconstructed domains separated by partial dislocations have previously been observed in twisted TMD bilayers.[19] In contrast, elongated and irregular domains may predominantly result from shear-induced interlayer sliding, with local strain gradients, wrinkles, defects, and mechanical pinning influencing the extent and direction of relative layer displacement.[1,7,50,51] Importantly, these mechanisms are not mutually exclusive: moiré reconstruction and interlayer sliding could occur simultaneously within the same crystal, with their relative contributions depending on the local mechanical conditions established during exfoliation.

The Au removal and redeposition experiment further highlights the importance of the initial exfoliation conditions. The disappearance of the KPFM domain contrast after Au removal, together with its absence upon redeposition onto fresh Au, indicates that static contact with Au alone is insufficient to reproduce the original interfacial response. Although the loss of electrostatic contrast does not necessarily imply the disappearance of the underlying structural domains, these observations are consistent with a history-dependent process in which the initial mechanical and interfacial conditions play a central role in establishing the observed domain landscape.

The sensitivity of domain formation to the $MoS_2$-Au interaction suggests that gold-assisted exfoliation could provide a route to controlling interlayer reorganization in few-layer crystals.

Although the mechanical conditions during exfoliation remain largely uncontrolled, parameters such as Au film morphology, interfacial adhesion, and the magnitude and direction of the applied force could influence the resulting domain landscape. Systematically varying these parameters may help identify the conditions that favor particular domain morphologies and improve their reproducibility. More broadly, controlling the relative contributions of interlayer sliding and moiré reconstruction could enable gold-assisted exfoliation to become a scalable strategy for generating exceptionally large moiré structures without deterministic layer assembly, potentially extending to other rhombohedral or polar van der Waals materials.

## Conclusions

We show that gold-assisted exfoliation spontaneously generates extended domain landscapes in bilayer and trilayer 3R-$MoS_2$ without deterministic layer assembly or intentional rotational alignment. The patterns span tens of micrometers, with patterned bilayer regions reaching lateral dimensions of $100 \times 100$ $\mu m^2$, and comprise triangular, elongated, and irregular domains with distinct surface-potential states. Spatially correlated KPFM and Raman measurements reveal complementary electrostatic and vibrational signatures of these domains. The correlation between domain formation and $MoS_2$-Au coupling, together with the absence of contrast recovery after Au removal and redeposition, supports a central role for the initial exfoliation conditions in driving interlayer reorganization. The observed morphologies are consistent with the coexistence of moiré reconstruction and shear-induced interlayer sliding, with their relative contributions varying locally. By simultaneously enabling large-area crystal isolation and interlayer reorganization, gold-assisted exfoliation offers a potential route toward scalable domain engineering in rhombohedral van der Waals materials. Controlling these competing mechanisms could ultimately enable the formation of exceptionally large moiré structures without deterministic layer assembly.

## Funding

A.R. acknowledges funding from the European Union under the Marie Skłodowska-Curie (GA 101109987). M.M.G., A.R. and P.A. acknowledge funding from the European Research Council (ERC) through the ERC StG HeaT2Defects project (GA 101163902). P.A. acknowledges support from the project PID2025-174685NB-I00; J. G.-H. from PID2022-138908NB-C32; and C. G.-N. and J. G.-H. from PID2025-170984NB-I00; all of them funded by MICIU/AEI/10.13039/501100011033. P.A., C. G.-N. and J. G.-H. also acknowledge the “Comunidad de Madrid” for the financial support to the CMOFs4water-CM Project (TEC-2024/ECO-332) through the R&D activities programme

“Tecnologías 2024”. A.C.-G. and C.M. acknowledge support from Grant PID2023-151946OB-I00, funded by MICIU/AEI/10.13039/501100011033 and by ERDF/EU. A.C.-G. also acknowledge funding from the European Research Council (ERC) through the ERC-2024 SyG SKIN2DTRONICS project (GA 101167218). ICMM-CSIC authors acknowledge support from the Severo Ochoa Centres of Excellence program through Grant CEX2024-001445-S, and the IFIMAC authors acknowledge support from the Maria de Maeztu program for Units of Excellence in R&D through Grant CEX2023-001316-M, both programs funded by MICIU/AEI/10.13039/501100011033.

# Supporting Information:

# Large-Area Interlayer Domain Formation in 3R-$MoS_2$ by Gold-Assisted Exfoliation: Towards Scalable Moiré Engineering

Mariana M. Gomes[1,2*], Aitor Zambudio[1,2,3], Andres Castellanos-Gomez[5], Carmen Munuera[5], Álvaro Rodríguez[1,2,5*], Pablo Ares[1,2,4]

[1]Departamento de Física de la Materia Condensada, Universidad Autónoma de Madrid

[2]Condensed Matter Physics Center (IFIMAC), Universidad Autónoma De Madrid, Madrid 28049, Spain.

[3]Optics and Nanophysics Research Center, Universidad de Murcia, Murcia, Spain

[4]Instituto Nicolás Cabrera (INC), Universidad Autónoma de Madrid, Madrid 28049, Spain.

[5]Instituto de Ciencia de Materiales de Madrid (ICMM-CSIC), C. Sor Juana Inés de la Cruz, 3, Madrid, 28049, Spain.

*Corresponding author(s): alvaro.rodriguezr@uam.es, mariana.mgomes@uam.es

**Table of contents:**

## S1. Identification of the number of layers in 3R-$MoS_2$

The number of layers in the exfoliated 3R-$MoS_2$ flakes was identified by combining optical microscopy and AFM topography. Figure S1 shows a representative flake containing monolayer (1L), bilayer (2L), and trilayer (3L) regions. The corresponding AFM height profile reveals successive steps between these regions, allowing their thicknesses to be distinguished.

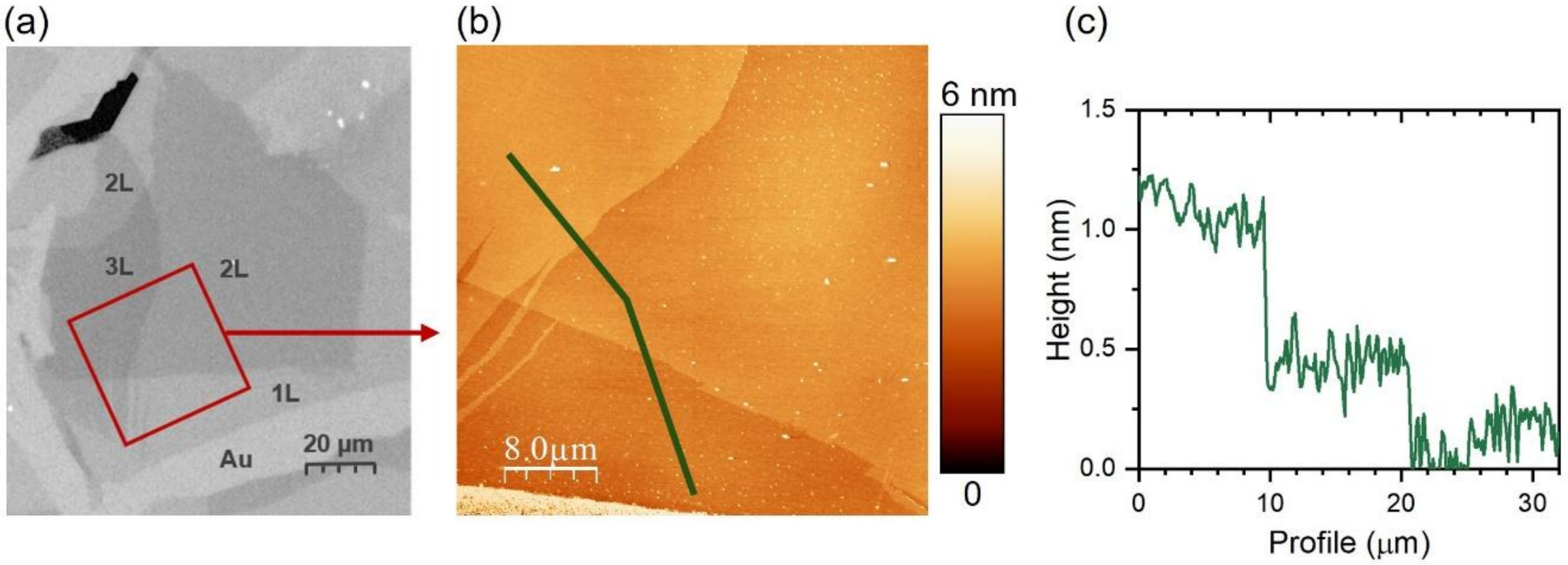

**Figure S1. Identification of the number of layers in exfoliated 3R-$MoS_2$ on Au.** (a) Optical microscopy image of a representative flake containing monolayer (1L), bilayer (2L), and trilayer (3L) regions. (b) AFM topography of the indicated region. (c) Height profile along the line marked in (b), showing the successive steps between regions of different thicknesses.

## S2. Additional KPFM images of bilayer and trilayer 3R-$MoS_2$

Additional KPFM measurements were performed on different samples to characterize the surface-potential contrast associated with the patterns observed in bilayer and trilayer 3R-$MoS_2$. Figure S2 provides a large-area view of the spatial distribution of these patterns, while Figures S3 and S4 show representative KPFM images and their corresponding surface-potential histograms. Two distinct potential states are identified in bilayer regions, whereas three states are observed in trilayers. The potential differences between these states are further examined through line profiles and bias-dependent measurements (Figures S5 and S6).

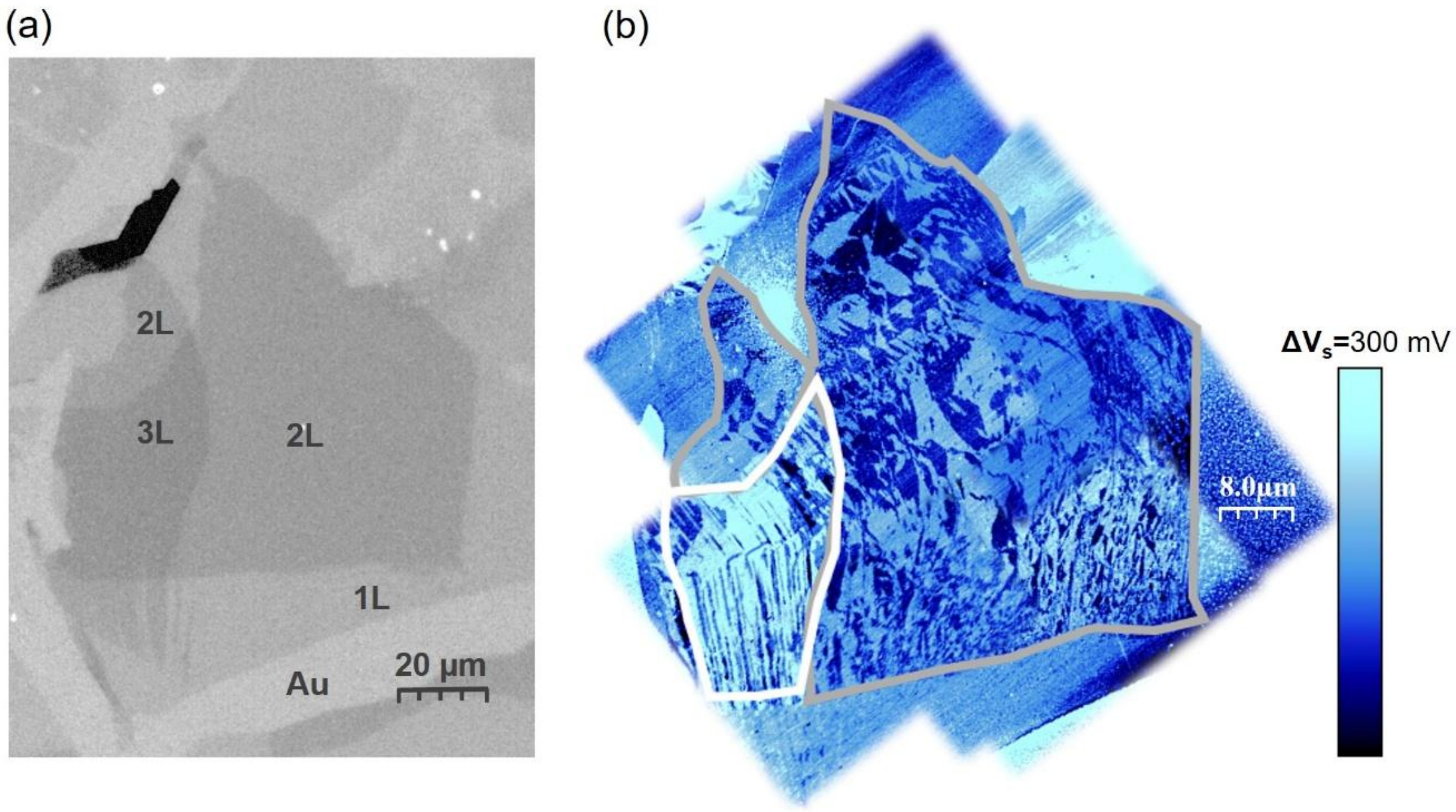

**Figure S2. Large-area KPFM characterization of 3R-$MoS_2$ on Au.** (a) Optical microscopy image of a large exfoliated flake containing bilayer (2L) and trilayer (3L) regions. (b) KPFM surface potential map of the same flake, presented as a mosaic assembled from multiple individual KPFM scans to cover the entire area.

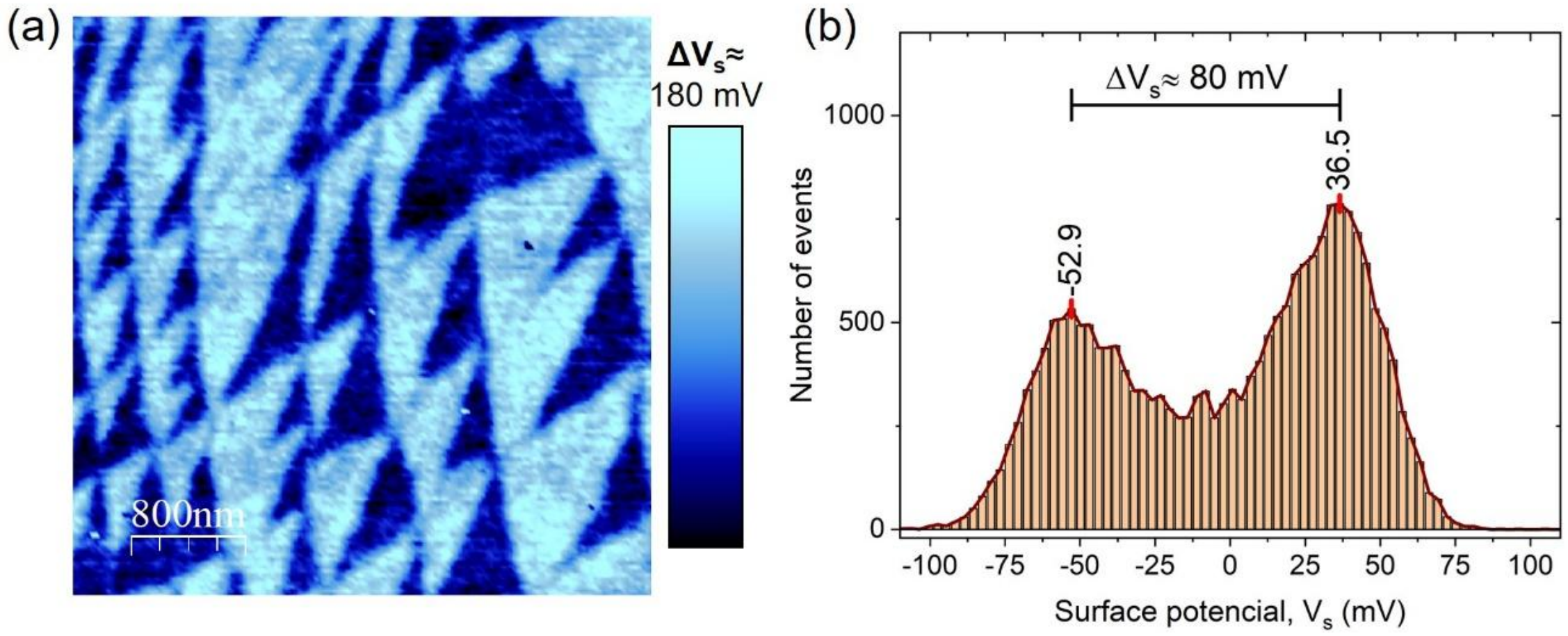

**Figure S3. Surface-potential distribution in bilayer 3R-$MoS_2$. (**a) KPFM image of a representative bilayer region showing two distinct surface-potential states. (b) Corresponding surface-potential histogram exhibiting two maxima separated by approximately 80 mV.

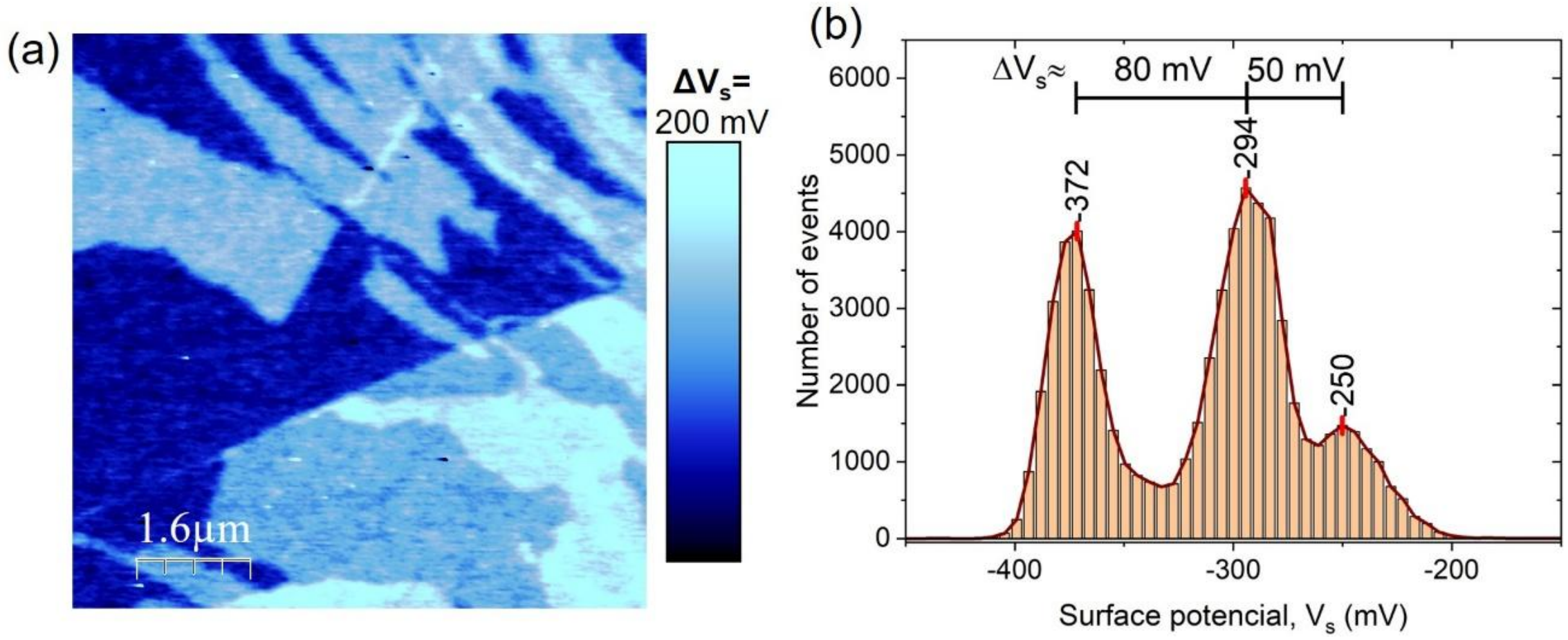

**Figure S4. Surface-potential distribution in trilayer 3R-$MoS_2$.** (a) KPFM image of a representative trilayer region showing three distinct surface-potential states. (b) Corresponding surface-potential histogram exhibiting three maxima, with differences of approximately 80 and 50 mV between adjacent states.

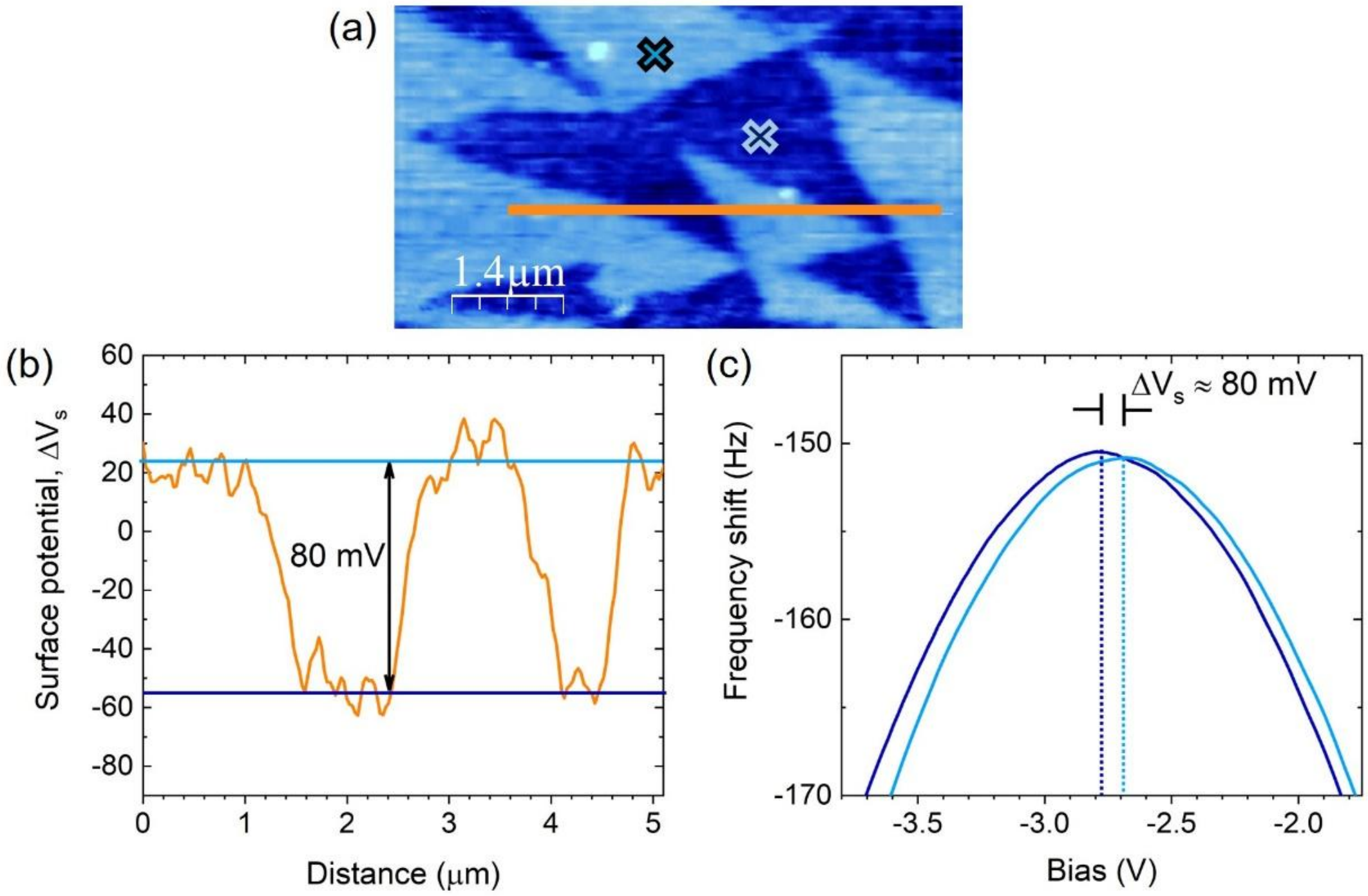

**Figure S5. Surface-potential contrast between domains in bilayer 3R-$MoS_2$.** (a) KPFM image showing two distinct surface-potential domains. (b) Surface-potential profile along the line indicated in (a), revealing a potential difference of approximately 80 mV. (c) Parabolic electrostatic response as a function of applied bias, measured at the positions marked in (a). The separation between the parabola vertices confirms a potential difference of approximately 80 mV between the two domains.

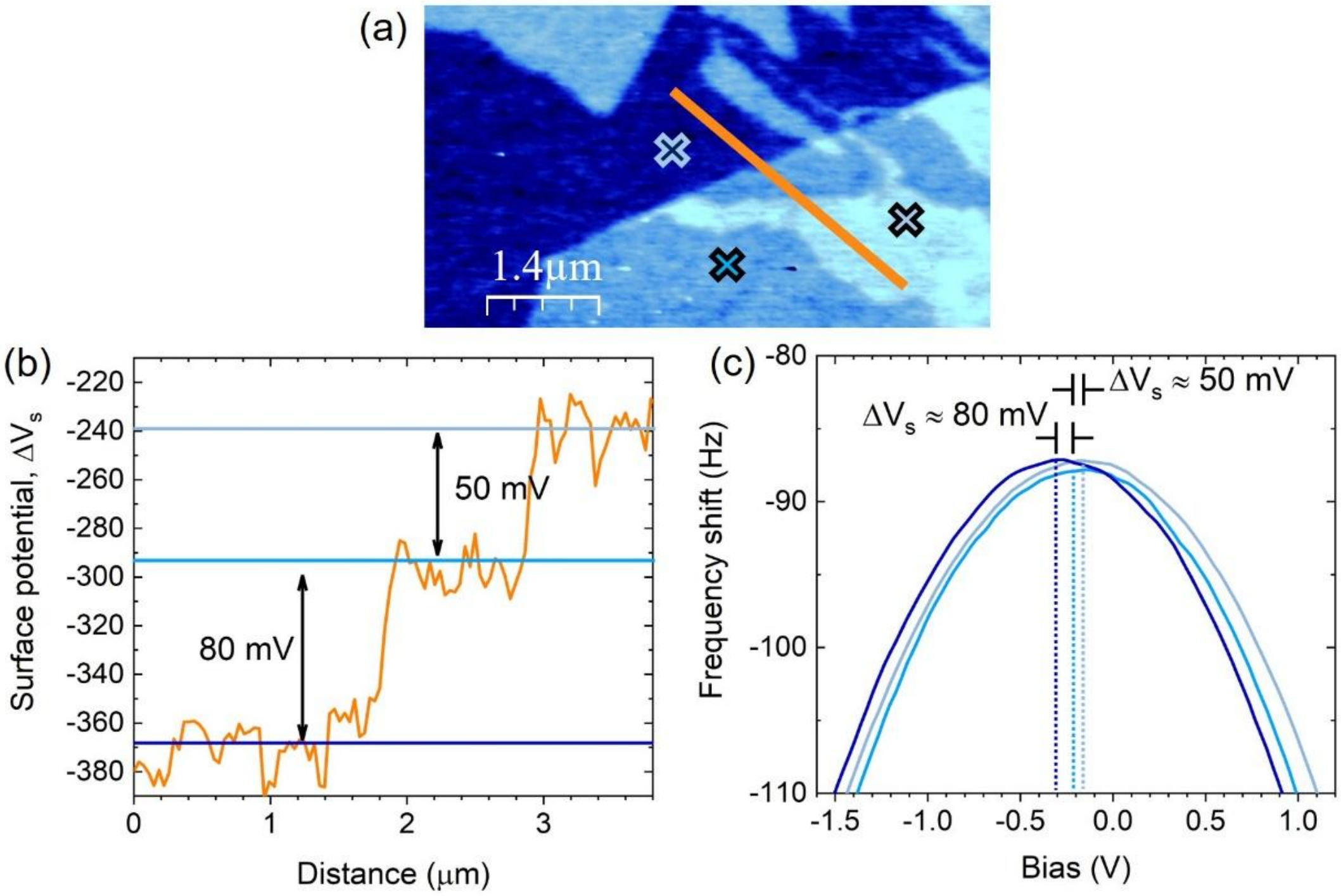

**Figure S6. Surface-potential contrast between domains in trilayer 3R-$MoS_2$.** (a) KPFM image showing three distinct surface-potential domains. (b) Surface-potential profile along the line indicated in (a), revealing potential differences of approximately 80 and 50 mV between adjacent states. (c) Parabolic electrostatic response as a function of applied bias, measured at the positions marked in (a). The separation between the parabola vertices confirms the potential differences observed in the KPFM profile.

## S3. Dependence of pattern formation on $MoS_2$-Au coupling

The analysis of the remaining Raman modes of the bilayer presented in Figure 3, is shown in Figure S7: low-frequency E(L) and high-frequency E(H) and low-frequency $A_1(L)$ components. Figure S7a shows a representative Raman spectrum acquired in a bilayer region, with the residuals plot confirming the quality of the Lorentzian fit. Unlike the high-frequency $A_1(H)$ mode discussed in the main text, the spatial maps of the Raman shifts of the E(L), E(H), and $A_1(L)$ modes (Figures S7b-d) do not exhibit a direct correlation with the domain structure resolved by KPFM. The higher dispersion observed in the $A_1(L)$ map is consistent with the lower intensity of this component, which leads to greater uncertainty in the peak position determination during fitting.

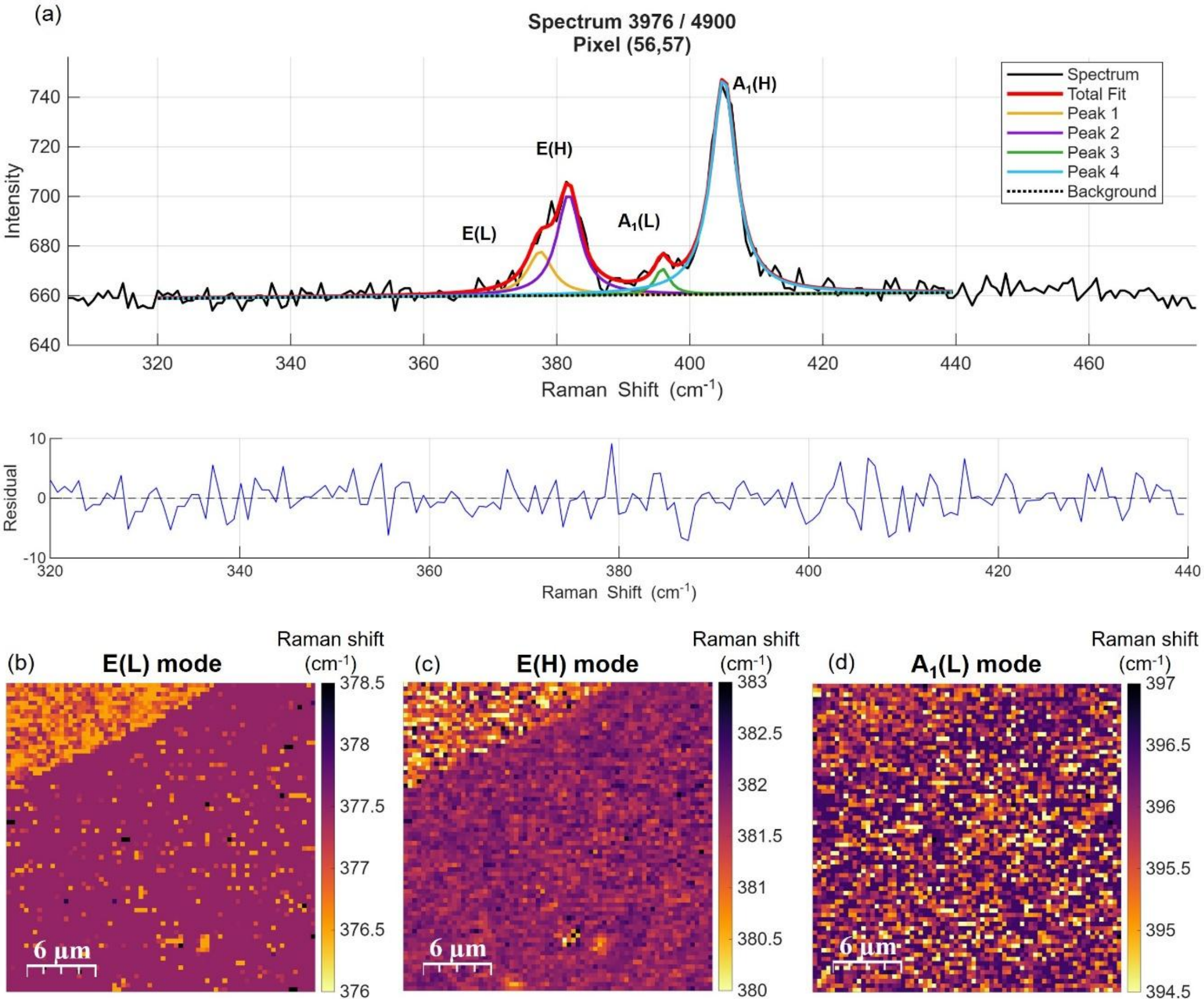

**Figure S7. Mapping of Raman modes.** (a) Representative fit of a Raman spectrum acquired in a bilayer region. Black line: experimental data; red line: total fit; yellow line: peak component of E(L) mode; purple line: peak component of E(H) mode; green line: peak component of $A_1$(L) mode; light blue line: peak component of $A_1$(H) mode. The residuals plot gives the quality of the fit. Maps of Raman shifts of (b) E(L), (c) E(H) and $A_1$(L) modes. Color bars represent the Raman shift range.

Figure S8 compares Raman spectra acquired from adjacent monolayer and bilayer regions in samples with and without domain patterns. While the monolayer spectra exhibit clear differences associated with the $MoS_2$–Au interaction, the bilayer spectra show no comparably distinct spectral signature correlated with the presence or absence of domains.

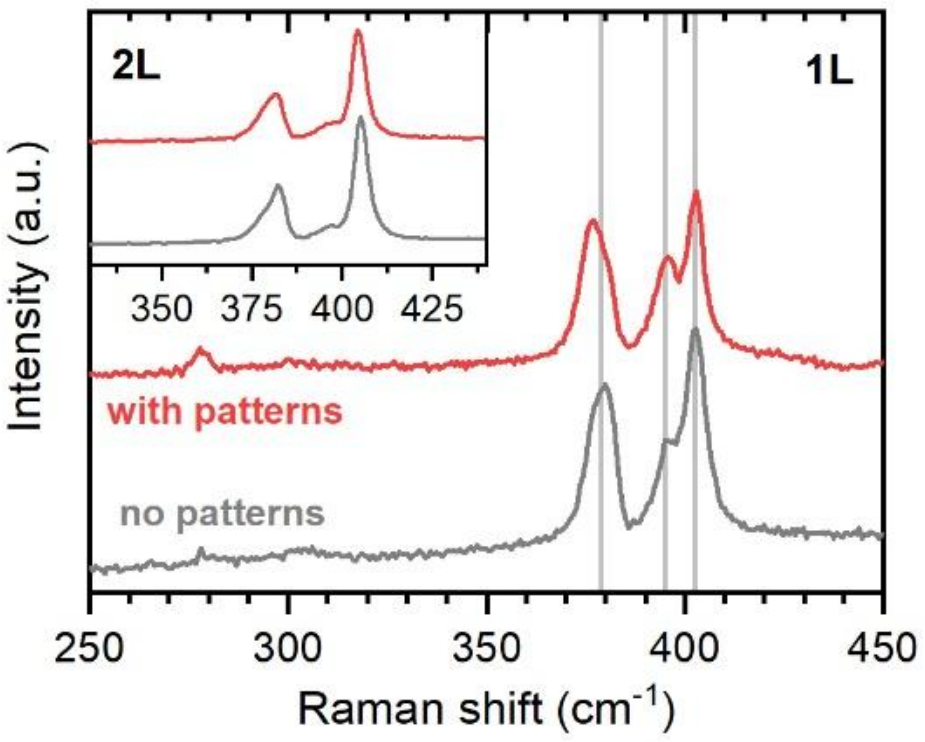

**Figure S8. Raman signatures of 1L and 2L in samples with and without domain patterns.** Raman spectra acquired from monolayer regions of patterned (red) and pattern-free (gray) samples, showing distinct signatures of $MoS_2$-Au interaction. The inset shows spectra acquired from adjacent bilayer regions of the corresponding samples, where no comparably distinct differences are observed.

To assess whether Au surface morphology could account for these differences, the surface roughness was compared between samples exhibiting patterns and those without patterns (Figure S9). Both groups show similarly low roughness values, with no apparent correlation between surface roughness and pattern formation. These observations suggest that surface roughness alone does not determine the emergence of the patterns.

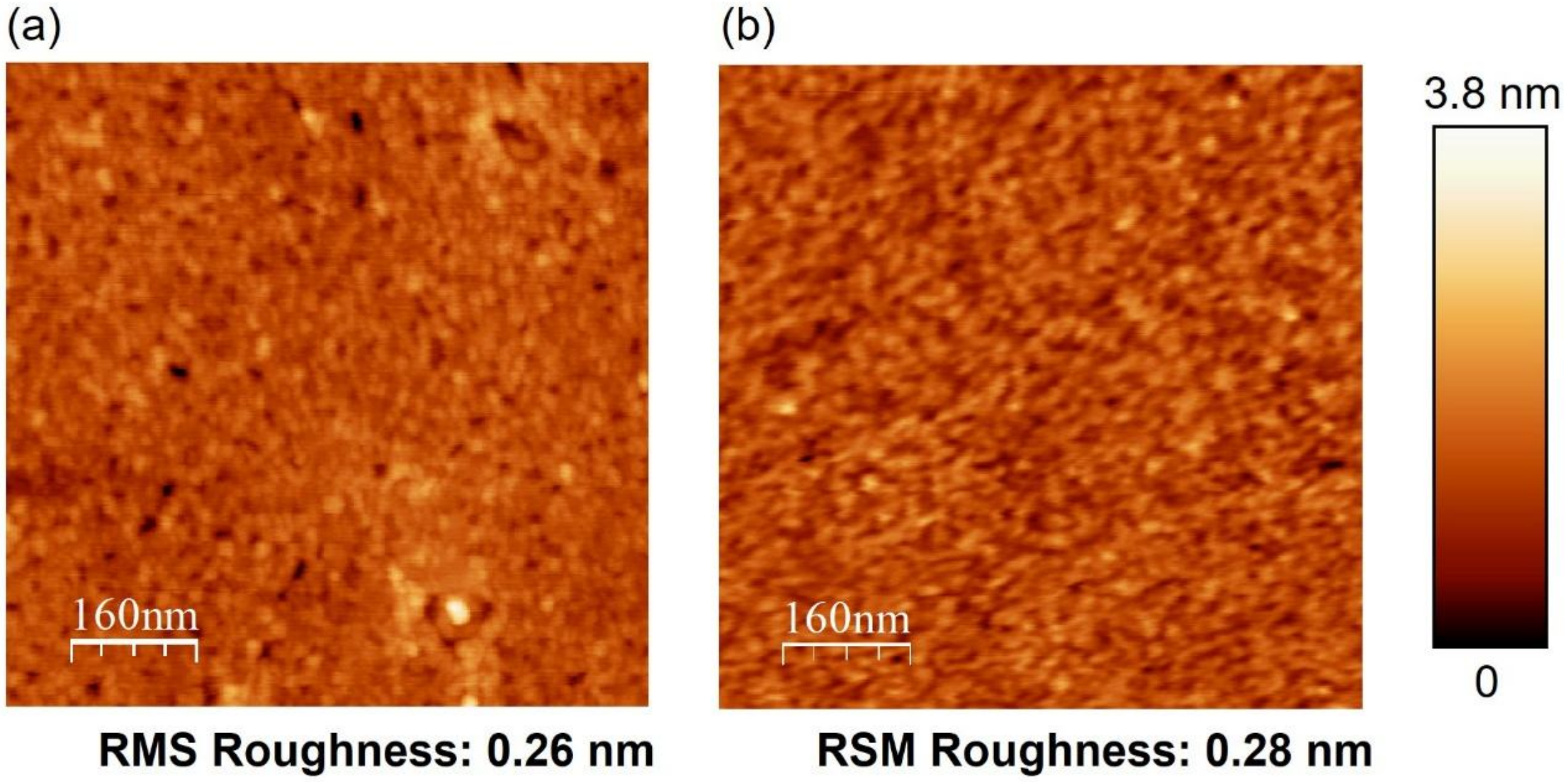

**Figure S9. Surface roughness of MoS2 monolayers on Au.** AFM topography of monolayer regions from samples in which bilayer $MoS_2$ regions exhibit or do not exhibit KPFM patterns. Both samples display similarly low surface roughness, indicating no apparent correlation between surface roughness and pattern formation**.**

## S4. Lateral force microscopy (LFM)

Figure S10 shows KPFM and lateral force microscopy (LFM) images acquired on the same bilayer $MoS_2$ region. The KPFM image, Figure S10(a), reveals a network of triangular-shaped domains that is also replicated by the lateral force measurement in Figure S10(b), acquired in the adhesive regime. This indicates that the stacking order modulation responsible for the KPFM contrast also produces measurable variations in the tip-sample interaction forces. Such an effect of visualizing domains with opposite polarization by Lateral Force Microscopy has been reported in [1].

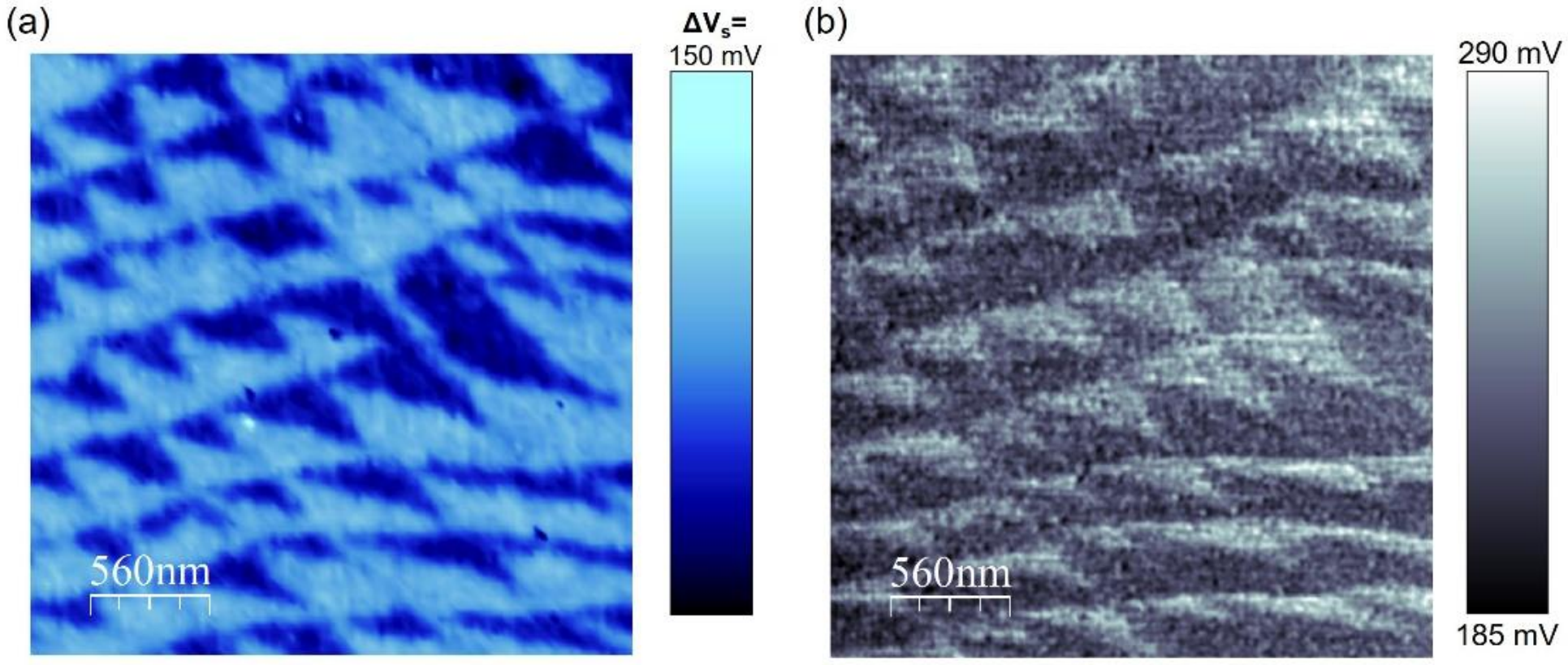

**Figure S10. KPFM and LFM of the same bilayer $MoS_2$ region exhibiting surface potential patterns.** (a) KPFM image showing triangular-shaped domains across the bilayer. (b) LFM image of the same region, acquired in the adhesive regime, displaying the same pattern probed by KPFM.

## S5. Au etching using a PVA protective layer

To evaluate the effectiveness of the PVA-assisted Au etching procedure developed in this work, we performed photoluminescence (PL) measurements on monolayer $MoS_2$ before and after Au removal (Figure S11). The PL signal, initially quenched by the interaction with Au, is recovered after removal of the Au film, leaving the monolayer supported on Ti. These results demonstrate the recovery of the optical response after Au removal and support the effectiveness of the PVA-assisted procedure in preserving the monolayer during transfer.

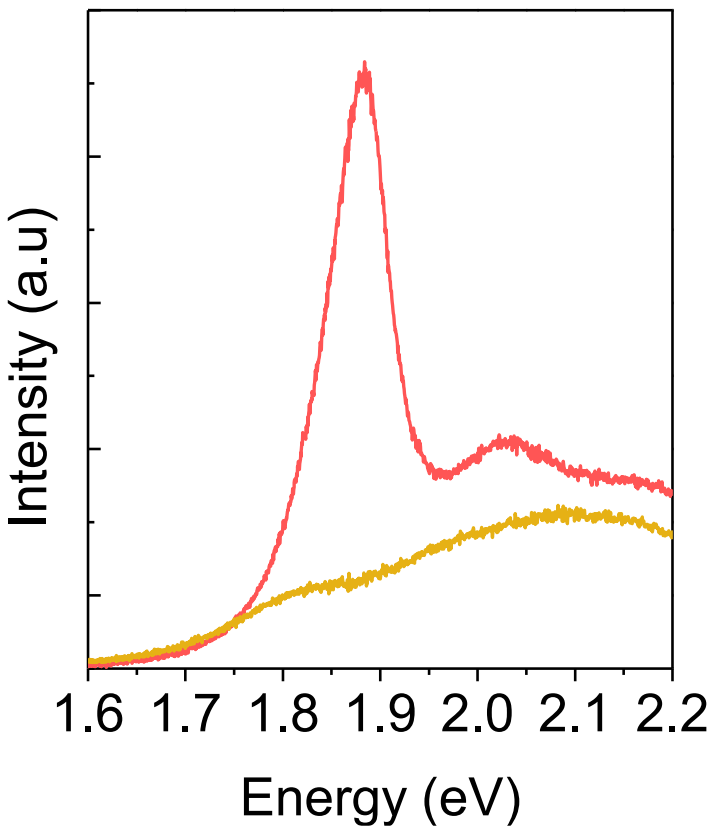

**Figure S11. Photoluminescence recovery in monolayer $MoS_2$ after Au removal**. PL spectra acquired from monolayer $MoS_2$ on Au in its original configuration (yellow spectrum), after removal of the Au film with the monolayer supported on Ti (red spectrum). The PL emission, strongly quenched on the original Au substrate, is recovered after Au removal.

To further investigate the role of the Au interface in pattern formation, additional KPFM measurements were performed before and after removal of the underlying Au film. Figure S12 shows a large-area bilayer region in its original configuration on Au, after Au removal, and following redeposition onto a fresh Au substrate. The surface-potential patterns observed on the original Au substrate disappear after etching and do not recover upon redeposition. Similar behavior is observed in trilayer regions (Figure S13), where the three distinct surface-potential states present on Au are no longer observed after its removal. These results further support the role of the original $MoS_2$–Au interface in the formation and stabilization of the patterns.

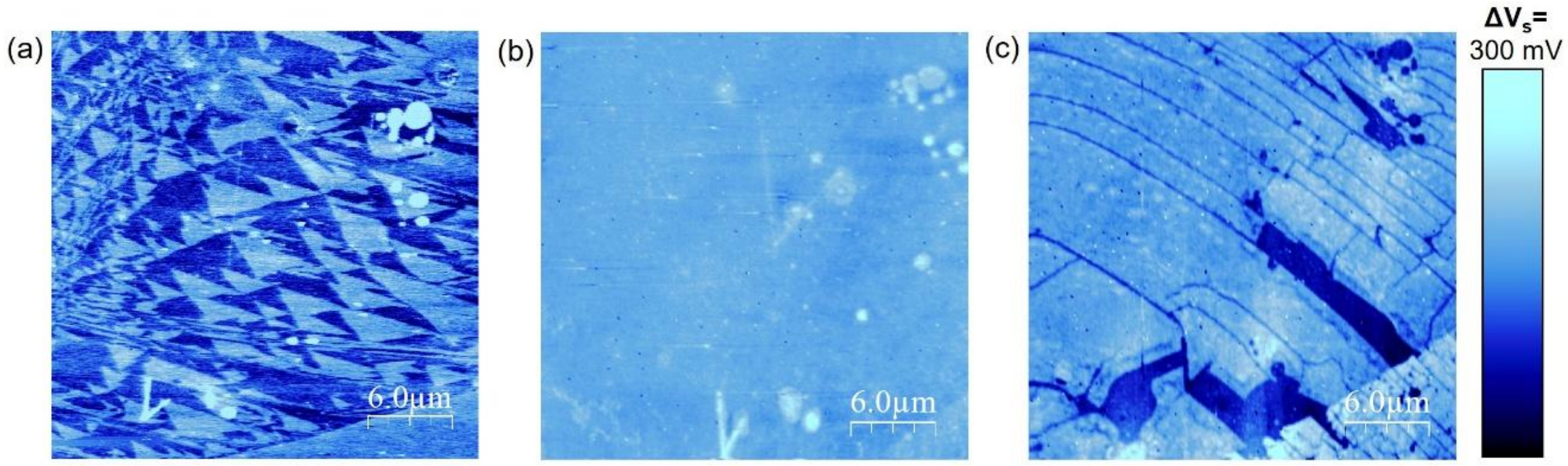

**Figure S12. Evolution of surface-potential patterns in bilayer 3R-$MoS_2$ during Au removal and redeposition.** Large-area KPFM images of the same bilayer region (a) on the original Au substrate, (b) after Au etching, with the flake supported on Ti, and (c) following redeposition onto a fresh Au substrate. The original surface-potential patterns disappear after Au removal and do not reappear upon redeposition.

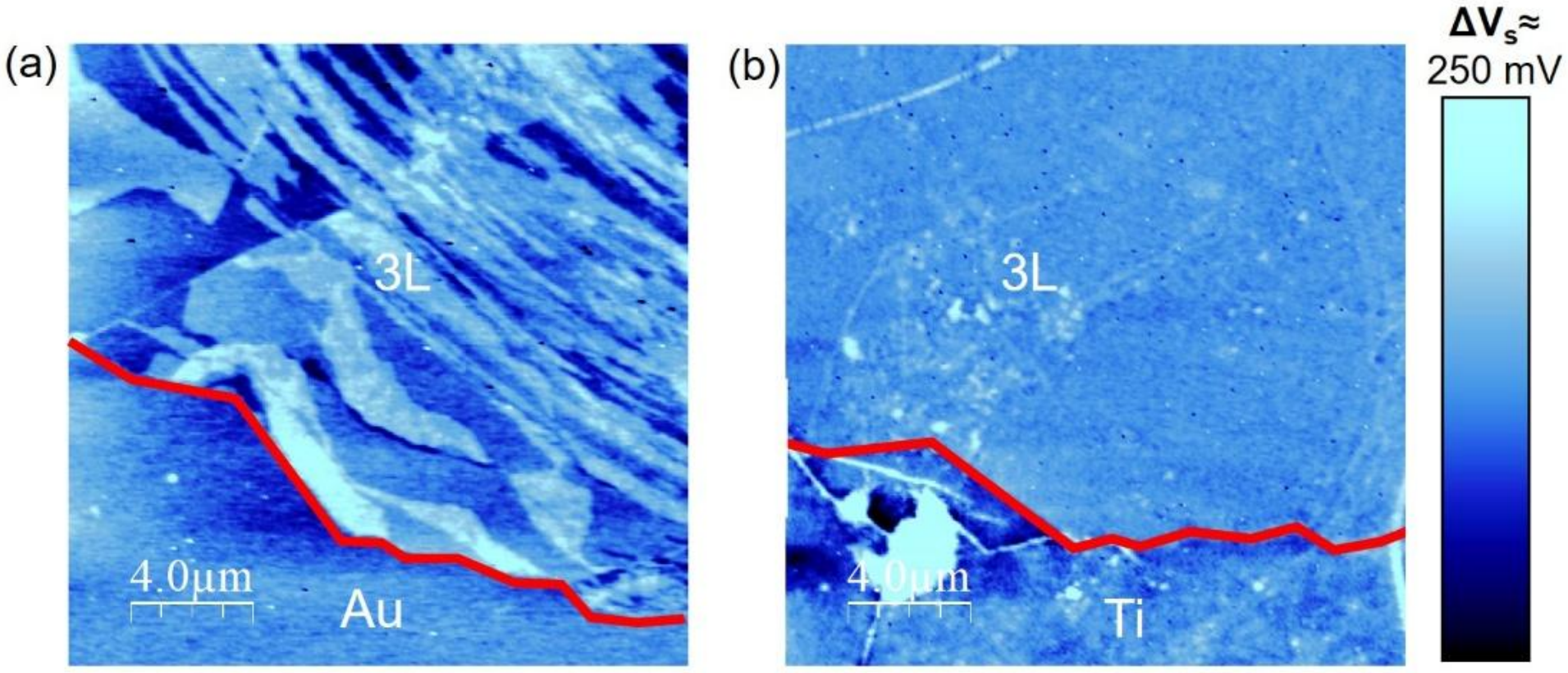

**Figure S13. Disappearance of surface-potential domains in trilayer 3R-$MoS_2$ after Au removal.** KPFM images of the same trilayer region (a) on the original Au substrate, showing three distinct surface-potential states, and (b) after Au etching, with the flake supported on Ti, where the original domain contrast is no longer observed. The red line indicates the boundary between the flake and the substrate.

## S6. Experimental section.

### Sample fabrication

Bulk 3R-$MoS_2$ crystals were purchased from HQ Graphene and mechanically exfoliated onto freshly deposited Au films (10 nm) supported on Si/$SiO_2$ substrates. A Ti layer (3 nm) was deposited prior to Au deposition to improve adhesion between the Au film and the underlying substrate. Metal films were prepared by either electron-beam evaporation or sputtering, using home-built deposition systems. This gold-assisted exfoliation procedure enabled the fabrication of large-area $MoS_2$ monolayers and few-layer flakes directly on the Au-coated substrates.

### Au removal method and transfer to a new substrate

To transfer exfoliated 3R-$MoS_2$ flakes from the original Au substrate to a fresh Au film, the following procedure was employed. First, poly(vinyl alcohol, PVA (Sigma-Aldrich) was spin-coated onto the sample to form a protective layer. The sample was then immersed in a commercial Au etchant solution (standard KI/$I_2$-based gold etchant, Sigma-Aldrich) for 30 min to fully dissolve the underlying Au film. The etchant penetrates through the PVA layer without dissolving it, allowing the underlying Au to be removed while preventing the flakes from floating freely. Consequently, the flakes remained supported on the Ti layer after Au removal. The sample was subsequently rinsed with deionized water and immersed in a clean deionized water bath at 70 °C for 10 min to dissolve the PVA layer and remove residual etchant, leaving the flakes supported on the Ti surface.

For the pick-up transfer process, a modified nail polish-assisted transfer method was employed, based on a previously reported procedure.[2] A transfer stamp was prepared by depositing a droplet of nail polish (Revlon Nail Enamel, Clear 771) onto a Kapton film supported by a thick poly(dimethylsiloxane), PDMS film attached to a glass coverslip. The nail polish was cured at 50 °C (see Figure S14). Using a micromanipulator transfer setup, the stamp was brought into conformal contact with the target flake, with the nail polish layer facing the flake. The substrate was then heated to 60-70 °C to promote adhesion between the nail polish and the flake, and subsequently allowed to cool to room temperature. The glass coverslip was then gently lifted, allowing the flake to be picked up by the stamp.

To deposit the flake onto fresh Au substrate, the stamp was aligned with the target surface and brought into contact. The substrate was then heated above 100 °C to release the flake onto the Au film. Finally, the sample was rinsed with acetone to dissolve the nail polish, leaving the transferred flake on the new Au substrate.

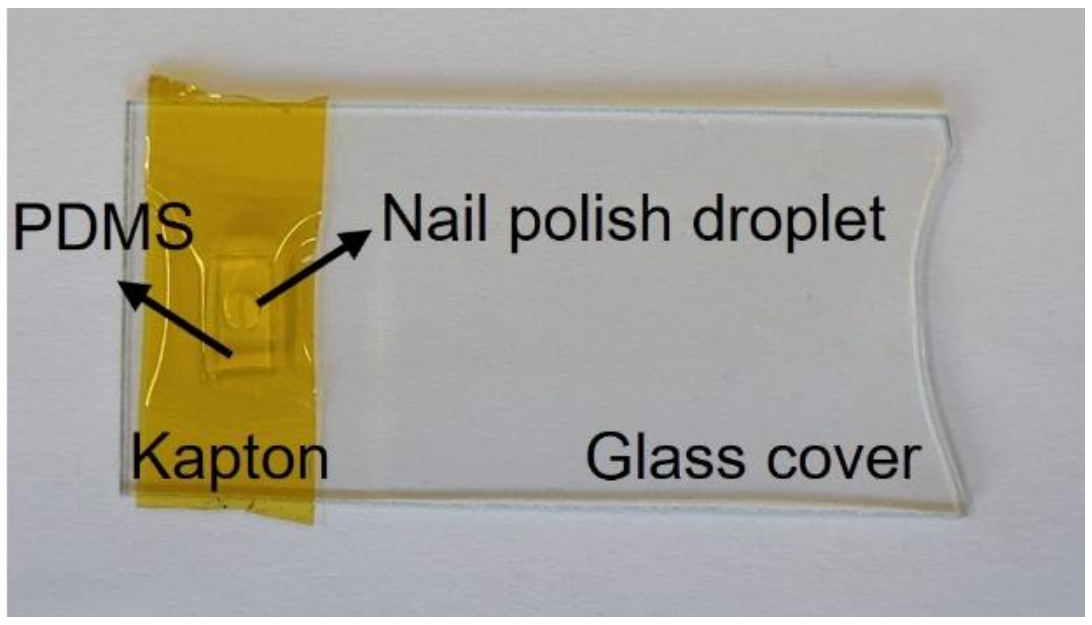

**Figure S14. Stamp assembly used for $MoS_2$ transfer.** Photograph of the transfer stamp consisting of a glass coverslip supporting a polycarbonate (PDMS) film and a Kapton layer, onto which a nail polish droplet was deposited and cured at 50 °C.

## Atomic force microscopy

Atomic force microscopy (AFM) measurements were performed using a Nanotec Electrónica S.L. AFM-based system equipped with WSxM software for data acquisition and image processing.[3,4] Topographic images were acquired in dynamic mode, while surface potential maps were obtained by Frequency-modulation Kelvin probe force microscopy (KPFM).[5,6] Pt/Ir-coated conductive probes (PPP-EFM, Nanosensors) with a nominal spring constant of 2.8 N/m and a resonance frequency of 75 kHz were employed. An AC Bias of 2.5 V at a frequency of 7 kHz was applied to the tip for KPFM imaging. Lateral force microscopy (LFM) experiments were conducted in high vacuum ($10^{-6}$ mbar), after conducting an in site surface cleaning procedure, consisting in scanning the sample with a regular AFM tip under a moderate applied normal force (NF < 30 nN). Measurements were performed immediately after this cleaning step to minimize potential re-adsorption, using a new LFM tip. Contact mode silicon tips (HQ:CSC38/Al BS, MikroMasch), with nominal tip curvature radius below 7 nm, a nominal spring constant of 0.3 N/m and a resonance frequency of 10 kHz were used.

### Raman spectroscopy

Raman spectroscopy measurements were performed using a WITec Raman microscope equipped with a 532 nm excitation laser. A 100× objective and a diffraction grating of 2400 lines/mm were employed for all measurements. The laser power was maintained below 0.3 mW to minimize local heating and potential sample damage. Raman spectra were acquired with an integration time of 60 s and fitted using Lorentzian line shapes.